\documentclass[conference]{IEEEtran}
\IEEEoverridecommandlockouts
\usepackage{cite}
\usepackage{amsmath,amssymb,amsfonts,amsthm}
\usepackage{booktabs} 
\usepackage{graphicx}
\usepackage{subcaption}
\usepackage{textcomp}
\usepackage{xcolor}
\usepackage{tikz}
\usetikzlibrary{positioning, arrows.meta, fit, calc}
\usepackage{mathtools}
\usepackage{xparse}  
\usepackage{enumitem}
\usepackage{xspace}
\usepackage{listings}
\usepackage{pgf}
\usepackage{dashrule}
\usepackage{quiver}
\usepackage{algorithm}
\usepackage{algpseudocode}
\usepackage{multirow}
\usepackage{stmaryrd}

\usepackage{siunitx}
\def\BibTeX{{\rm B\kern-.05em{\sc i\kern-.025em b}\kern-.08em
             T\kern-.1667em\lower.7ex\hbox{E}\kern-.125emX}}

\newtheorem{definition}{Definition}

\newcommand\NAME{NIR2FPGA\xspace}

\usepackage[
    colorlinks=true,
    linkcolor={blue!60!black},
    citecolor={blue!60!black},
    urlcolor={blue!60!black},
    pdfborder={0 0 0}
]{hyperref}

\begin{document}
\sisetup{detect-weight=true}

\title{
    \NAME: Compiling Dataflow Accelerators from the Neuromorphic Intermediate Representation
    \thanks{This work was supported by UK Research and Innovation [EP/S024298/1] and the Delft Open Hardware Research Stimulation Fund}}

\author{
    Michail Rontionov$^{1\dagger}$,
    Francisco Ayala Le Brun$^{2}$,
    Nassim Beladel$^{3}$,\\
    David Thomas$^{1}$,
    Charlotte Frenkel$^{4}$,
    Jens Egholm Pedersen$^{5\ddagger}$\\
    $^{1}$University of Southampton, Southampton, UK \quad
    $^{2}$Independent Researcher, Netherlands\\
    $^{3}$ETH Zürich, Zürich, Switzerland \quad
    $^{4}$Delft University of Technology, Netherlands\\
    $^{5}$University of Southern Denmark\\
    Emails: $^{\dagger}$ \texttt{m.rontionov@soton.ac.uk}, $^{\ddagger}$ \texttt{jeped@sdu.dk}
}

\maketitle

\begin{abstract}
Neuromorphic computing algorithms and hardware exploit temporal sparsity of neural computation to reduce energy and latency relative to conventional neural networks.
The co-design gap between neuromorphic hardware and software platforms remains a significant barrier to progress in the field.
The Neuromorphic Intermediate Representation (NIR) addresses this by formalising computations as platform-independent graphs of dynamical systems, representing neuromorphic computations as a composition of ``primitives'' which build up complex models or spiking neural networks (SNNs).
So far, NIR has been successfully used as a comparability layer across various platforms, but there have been no formal efforts to evaluate its effectiveness to communicate semantics across the stack.
In this paper, we test this assumption by constructing a  compiler that lowers a NIR graph into a digital circuit, executable by an FPGA.
We assert that a compiler approach provides two distinct advantages: primitive-level verification and general applicability of the framework.
  We (1) establish a theoretical framework to carry NIR primitives across various computational environments, (2) implement a toolchain, \NAME, to compile an input NIR graph into a streaming dataflow accelerator optimised for throughput, and (3) evaluate our claimed advantages using the output accelerator targetting a PYNQ-Z2 FPGA.
  To evaluate the effectiveness of primitive-level verification, we show the discretisation and quantisation effects of our accelerator, which outlines how an accelerator can be verified bottom up.
  We demonstrate general applicability by successfully compiling a spiking wavelet encoder for the MIT-BIH dataset and a dense network solving MNIST.
  The wavelet encoder is able to effectively encode a signal from the MIT-BIH dataset at 2,848 samples per second, and the MNIST network compares favourably in performance and utilisation metrics, processing 2.8x more images than Spiker+.
  Together, we demonstrate a novel FPGA-first use of NIR's expressive theoretical foundations and a method to develop neuromorphic dataflow accelerators, providing insight into the required transformations, and lay the groundwork for future iterations on using NIR as a specification across the co-design stack.
\end{abstract}


\section{Introduction}
\begin{figure}[t]
  \centering
  \includegraphics[width=8.7cm, height=9cm]{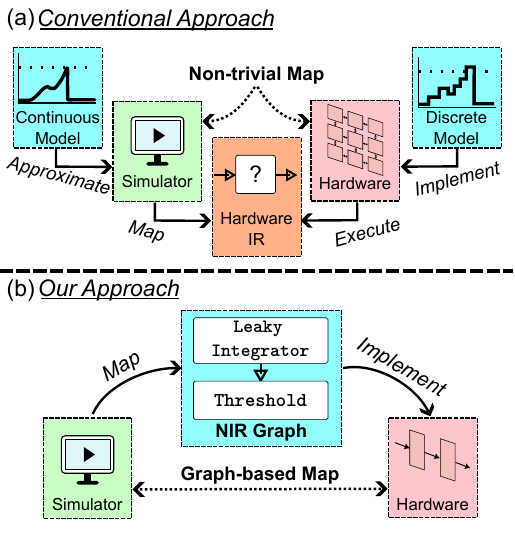}

  \caption{\label{fig:nirarch} Typical neuromorphic hardware development approach vs. our proposal. (\textbf{a}) Simulator and hardware sources start from different domains, introducing hard-to-catch ambiguities making for a difficult mapping. (\textbf{b}) We propose to centralise these assumptions to NIR, move the problem to defining correct mapping and implementation functions.}
\end{figure}
Artificial Intelligence (AI) at the edge addresses many concerns with existing centralised methods, such as privacy, latency, and power consumption \cite{edge_ai, edge_lat, edge_sec}.
Bringing AI to the edge, however, requires new approaches to system-level efficiency \cite{scale}.
\textit{Neuromorphic computing} introduces \textit{spiking neural networks} (SNNs), inspired by biological neurons \cite{58356}, with opportunities for lower latency and power footprints compared to standard artificial neural networks (ANNs) \cite{frenkel2023bottom}.

SNNs are well explored in analogue \cite{brain-inpsired-memristors, ielmini2021brain}, digital \cite{bluehive, minitaur, s2n2, deepfire, deepfire2, cerebron, Skydiver, FireFly, Fireflyv2, frenkel2020odin, frenkel2022reckon}, and mixed-signal \cite{richter2024dynapse, pehle2022brainscales} domains.
This diversity introduces a significant barrier for algorithm and hardware \textit{co-design}.
Even for purely digital hardware, the variety of starting points for algorithms and the large design space of accelerators creates non-trivial assumptions when transforming between the two.
Figure~\ref{fig:nirarch}a illustrates this challenge; the conventional approach to hardware design introduces many assumptions from the simulator side (top left).
This hinders co-design by (i)~tying research to specific models, environments, and compilers, and (ii)~introducing a gap between the simulator and hardware due to differences in continuous and discrete representations.
Overcoming these hindrances requires special care in dealing with the precise details of the conversion steps, including temporal resolution and number representation, which raises non-trivial trade-offs between exploration and simulation speed.

We propose to leverage the \textit{Neuromorphic Intermediate Representation} (NIR) \cite{nir} to solve the challenges with co-design, represented in Figure~\ref{fig:nirarch} (bottom).
NIR introduces a graph-based intermediate representation (IR) to describe SNNs, similar to ONNX \cite{ONNX_2023} in machine learning, which enables the flexible inter-operation of popular software frameworks and hardware platforms.
So far, NIR is \emph{supported} by BrainScaleS \cite{brainscales}, Intel Loihi \cite{loihi}, SynSense Speck \cite{richter2023speck}, SynSense Xylo \cite{xylo}, and SpiNNaker2 \cite{spinnaker2}.

We leverage NIR to serve as the ultimate \emph{formal specification} for neuromorphic computing rather than just a \emph{compatibility} layer.
Figure~\ref{fig:nirarch}b visualises our thinking; instead of introducing assumptions at the model and simulator level, we assume that a simulator's network representation can be faithfully transformed to a NIR graph, and then implement NIR primitives directly.
We demonstrate that by designing hardware compilers around NIR, we shorten the representational distance between the hardware and the simulator assuming the following three conditions: (i)~the simulator exports to NIR, (ii)~the hardware accelerator specifies precisely which NIR operations (primitives) it supports, and (iii)~both have been tested to demonstrate correct behaviour on the same graphs.
This approach abstracts the problem of choosing a simulator, and instead introduces a formal system in which starting assumptions and ambiguities can be directly encoded.

We introduce \emph{\NAME}, a Python- and SpinalHDL-based compiler for systematically transforming a spiking neural network, defined by a NIR graph, into a circuit that can then be synthesised and implemented on an FPGA.
The compiler is responsible for three main transformations: Discretisation, Quantisation and Compilation, which progressively transform a continuous time, continuous space NIR graph to a discrete circuit in Verilog.

We focus on three NIR computational primitives: the leaky integrator ($\mathtt{LI}$), leaky integrate-and-fire ($\mathtt{LIF}$), and a linear ($\mathtt{Affine}$).
NIR's compositional property allows the compiler to produce arbitrary models, which we showcase with a network for signal processing and a network for MNIST classification.
The code and implementation details for the approach are open-source at \href{https://github.com/mront.io/nir2fpga}{github.com/mront.io/nir2fpga}.


\section{Background and related work}

\subsection{Spiking neural networks}
\label{sect:snn}
Spiking neural networks (SNNs) are inspired by biological nervous systems and are described as hybrid dynamical systems \cite{brette2007simulation} combining continuous-time differential equations with discrete events \cite{gerstner2014Neuronal}. A canonical example is the leaky integrate-and-fire (LIF) neuron, which integrates input current $I(t)$ into a membrane potential $v_\text{mem}(t)$ parameterised by a resistance $R$, leakage time constant $\tau$, and leak potential $v_{\rm leak}$ \cite[(1.3)]{gerstner2014Neuronal}:
\begin{equation}
  \tau \dot{v}_\text{mem}(t) = \left(v_\text{leak}-v_\text{mem}(t)\right) + RI(t),
\end{equation}
where we assume unit resistance $R$ in the following. When $v_\text{mem}(t)$ reaches a firing threshold $\theta_{\rm threshold}$, the neuron emits a spike and resets to $v_{\rm reset}$. Variants include the integrate-and-fire model, which omits the leak term, and CuBa-LIF models with greater biophysical detail \cite[Ch.~2]{gerstner2014Neuronal}.

\subsection{Neural Network Quantisation}
Digital hardware uses floating point to represent divisible spaces \cite{ieee754}, whose operations are more expressive than their integer counterparts \cite{fixvsfloat, fixvsfloat2}.
To improve the performance of a neural network on any digital hardware, including FPGAs, it is common to quantise a network's weights and activations onto a fixed-point or integer grid \cite{quantization, quantization2}.
Post-training quantisation (PTQ) calibrates that grid from recorded activations without retraining, and quantisation-aware training (QAT) injects the quantiser into the forward pass and retrains.
As the quantiser has zero gradients almost everywhere, QAT propagates gradients with a straight-through estimator (STE) \cite{bengio2013ste}, optionally learning the stepsize itself \cite{esser2020lsq}.
Spikes in spiking networks add two additional quantisation targets: the spike, addressed by surrogate gradients \cite{neftci2019surrogate}, and the membrane potential as a state variable.
Quantisation errors accumuluate in the membrane over time \cite{yin2024mint} which might not be captured by accuracy, motivating direct evaluation with the source model \cite{smith2026beyond}.

\subsection{Neuromorphic Intermediate Representation}
\label{sect:nir}
IRs are common when translating between higher- and lower-level abstractions and frequently appear in compilers \cite{cooper2022engineering, lattner2020mlir}.
In standard machine learning applications, ONNX \cite{ONNX_2023} is a common intermediate representation for neural networks that is simulator-independent.
Its models are structured as directed graphs in which nodes represent individual computational operators (such as convolutions, activations, and matrix multiplications) and edges represent the data tensors flowing between these discrete operations.
Neuromorphic computing models are typically defined as a set of ordinary differential equations (ODEs) \cite{abreu2024neuromorphic}, creating a difficult challenge for correct representations of SNNs.

The Neuromorphic Intermediate Representation (NIR) \cite{nir} addresses this challenge by breaking down complex equations into  computational \emph{primitives}.
Primitives are defined as irreducible differential equations that have been derived from the Spike Response Model (SRM)~\cite{srm}.
Primitives can build up complex neuron models, network layers or full networks when composed together. For example, the description of the LIF neuron in Section~\ref{sect:snn} can be described by the composition of the Leaky Integrator ($\mathtt{LI}$) and the $\mathtt{Threshold}$ primitives\footnote{https://neuroir.org/docs/primitives/}.
\begin{align}
  \label{eq:linear}
  \mathtt{Affine} &\coloneqq WI + b\\
  \label{eq:li}
  \mathtt{LI} &\coloneqq \tau \dot{v}_\text{mem}(t) = (v_\text{leak} - v_\text{mem}(t)) + R I(t)\\
  \label{eq:thresh}
  \mathtt{Threshold} &\coloneqq \delta(v_\text{mem}(t) - \theta_\text{threshold})\\
  \label{eq:lif}
  \mathtt{LIF} &\coloneqq \vcenter{\hbox{\begin{tikzpicture}
        \node (A) at (0,0) {$\mathtt{LI}$};
        \node (B) at (3,0) {$\mathtt{Threshold}$};
        \node (C) at (1.5,0.5) {$\mathtt{Affine}$};
        \draw[->] (A) -- (B);
        \draw[->] (B) |- (C);
        \draw[->] (C) -| (A);
      \end{tikzpicture}}}
\end{align}
where change in membrane voltage $\dot{v}_\text{mem}$ in the $\mathtt{LIF}$ node is reset to $v_{\rm reset}$ immediately following each spike emitted by the $\mathtt{Threshold}$ node.

$\mathtt{LI}$, $\mathtt{Threshold}$ and $\mathtt{LIF}$ represent the differential equations of primitives, with $\mathtt{LIF}$ being the composition of a Leaky Integrator and the Threshold primitive. Furthermore, the current-based LIF neuron can be expressed by the following NIR graph:
\begin{equation}
  \label{eq:cubalif}
  \mathtt{CuBaLIF} \coloneqq \mathtt{LI} \to \mathtt{Affine} \to \mathtt{LIF}
\end{equation}

Decomposing graphs in this way provides a level of granularity that permits more sophisticated algorithms, mappings, and optimisations, similar to operations on syntax trees in compilers \cite{lattner2020mlir}. Many neuromorphic simulators, such as Sinabs \cite{sinabs}, and Norse \cite{norse}, have full or partial support for describing their internal SNN representations with a NIR graph, highlighting its interoperability. We now propose to exploit the compositionality of NIR to decompose hardware into primitives and design specifications.

\subsection{Accelerating SNNs on FPGAs}
\label{sect:accelerators}
The flexibility of FPGAs make them a natural target for accelerating SNNs, ranging from large-scale multi-FPGA deployments \cite{bluehive} to event-driven architectures with axonal delays \cite{minitaur, s2n2}, performance-optimised designs through pipelining and sparsity exploitation \cite{deepfire, deepfire2, cerebron, Skydiver, FireFly}, and design space explorations of neuron density and models \cite{abderrahmane, hw-neurons}.

In order to reduce the design time of generating one-off hardware for a specific set of workloads, there has been increasing interest in end-to-end compilers that translate high-level (e.g., PyTorch) models into synthesisable logic. Key examples targeting SNNs are E3NE \cite{e3ne} and Spiker+ \cite{spiker, spiker+}.
Spiker+ provides a custom Python library to define and train SNNs using a wrapper over the SNNTorch library, and compiling SNNTorch layers to VHDL hardware modules, followed by a quantisation optimisation run.
We compare our work with end-to-end compilers; we aim to address the extensibility and flexibility of simulator and neuron model support with our NIR-centric approach.

\section{Theoretical Framework}
\label{sect:theory}
The design of an end-to-end digital neuromorphic platform requires translating the network of continuous-time neural equations into a quantised model executed on hardware.

Existing IRs such as NIR \cite{nir} and ONNX \cite{ONNX_2023} capture network structure, but do not detail the relationship between the specification and its hardware realisation.
Across ad-hoc discretisation, quantisation, and code-generation steps, this relationship is challenged, sometimes eroded to the point that the hardware's behaviour no longer matches the specification.
Below, we make this relationship explicit by formalising the translation as three transformation between four computational models, with NIR serving as an underlying shared specification.
This framing lets us localise behavioural divergence to individual transformation steps, allowing for a directed design methodology.

\subsection{Computational Primitives as a Typed Specification}
We define computational primitives, computational spaces, and the mappings between them.

\begin{definition}[Computational Primitive $p \in \mathbb{P}$]
  \label{def:primitive}

  A computational primitive is a tuple
  \[
    p = \langle \iota,\ e,\ \theta,\ p_\text{in},\ p_\text{out} \rangle \in \mathbb{P}
  \]
  where $\iota$ is a unique identifier; $e$ is a bounding hybrid differential
  equation which characterises the primitive's dynamics; $\theta = \{n_i : \tau_i\}$
  is a finite set of parameters with name $n$ and shape $\tau$; $p_\text{in}, p_\text{out}$
  are finite sets of typed input and output ports; and $\mathbb{P}$ is the set of all primitives.
  A primitive specifies the \emph{characteristic} of a computation: the differential function which should match its behaviour.
\end{definition}

\begin{definition}[Computational Primitive Composition $a \to b$]
  Two computational primitives $a, b$ can be composed together, written $a \to b$, if the type of the output ports of $a$  match the type of the input ports of $b$.
\end{definition}

\begin{definition}[Computational model $\mathcal{M}$]
  \label{def:computable-space}
  A computational model $\mathcal{M}$ describes the necessary numerical domains for the evaluation of a computational primitive. A primitive requires a \textbf{time} domain (e.g. a dependence on time), along with a \textbf{space} (state and parameters).
\end{definition}

  \begin{table}[htbp]
    \caption{\label{tab:m} Computational models ($\mathcal{M}$) in this work.}
    \centering
    \normalsize
    \begin{tabular}{l|l|l}
      $\mathcal{M}$ & Time & Space\\
      \hline
      ODE & $\mathbb{R}$ & $\mathbb{R}$\\
      Discrete & $\mathbb{Z}$ & $\mathbb{R}$\\
      Quantised & $\mathbb{Z}$ & $\mathbb{Q}_{Q_m.Q_f}$\\
      Circuit & $\mathbb{B}^t$ & $\mathbb{B}^n$\\
    \end{tabular}
  \end{table}

  Table~\ref{tab:m} encodes the computational models we use in this paper.
  A primitive in hybrid ODE form encodes a continuous-time evaluation over $\mathbb{R}$.
  A discrete model has a fixed-step time, which can be represented on a grid as the integers ($\mathbb{Z}$).
  Quantisation goes further by lowering the space into the quotients ($\mathbb{Q}$), where state, parameters and signals are represented as a fixed-point number $\mathbb{Q}_{Q_m.Q_f}$, with $Q_m$ integer and $Q_f$ fractional bits.
  Finally, a circuit representation restricts time and time into  \emph{t}-bit and \emph{n}-bit vectors respectively.


\begin{definition}[Realisation space $\mathbb{P}_{[\mathcal{M}]}$]
  \label{def:pmap}
  A primitive $p \in \mathbb{P}$ is \textbf{realisable} in a computational model $\mathcal{M}$ when there exists an interpretation $r$ over $\mathcal{M}$ with parameters and ports typed in $\mathcal{M}$.
  Such an $r$ is a \emph{realisation} of $p$ in $\mathcal{M}$
  \[
    \mathbb{P}_{[\mathcal{M}]} = \{(p, r)\colon r\ \text{is a realisation of}\ p \ \text{in}\ \mathcal{M}\}.
  \]
  Every realisation in $\mathbb{P}_{[\mathcal{M}]}$ is the concrete embodiment of some abstract primitive in $\mathbb{P}$.
  The canonical projection
  \[
    \pi_\mathcal{M}: \mathbb{P}_{[\mathcal{M}]} \to \mathbb{P}, \quad (p, r) \mapsto p
  \]
  recovers that primitive by forgetting the model-specific interpretation $r$.
  The four realisation spaces of interest are
  $\mathbb{P}_{[\mathrm{ODE}]}$, $\mathbb{P}_{[\mathrm{Discrete}]}$,
  $\mathbb{P}_{[\mathrm{Quantised}]}$, and $\mathbb{P}_{[\mathrm{Circuit}]}$,
  corresponding respectively to the reference dynamics, the simulation reference,
  the quantised simulation, and the FPGA implementation.
\end{definition}

With these definitions, compiling NIR to digital neuromorphic hardware reduces to the following mapping we expand and explore below
\begin{equation}
  \label{eq:easy}
  {\mathbb{P}_{[\text{ODE}]}} \to {\mathbb{P}_{[\text{Circuit}]}}.
\end{equation}

\subsection{Transformations}
\label{sect:trans}
Inspired by the approach of the Multi-Level Intermediate Representation (MLIR) \cite{lattner2020mlir}, where compilation is defined as the translation from one intermediate representation (IR) to another, we decompose \eqref{eq:easy} into four IRs, representing 1) continuous, 2) discrete, 3) quantised, and 4) circuit forms.
\begin{equation}
  \label{eq:square}
  \begin{tikzcd}[row sep=large, column sep=huge]
    {\mathbb{P}_{[\text{ODE}]}}
    \arrow[r, "\text{Discretise}"]
    \arrow[d, dashed, "\text{Compile}"']
    & {\mathbb{P}_{[\text{Discrete}]}}
    \arrow[d, "\text{Quantise}"] \\
    {\mathbb{P}_{[\text{Circuit}]}}
    & {\mathbb{P}_{[\text{Quantised}]}}
    \arrow[l, "\text{Translate}"]
  \end{tikzcd}
\end{equation}


An SNN described by primitive space $\mathbb{P}_\text{[ODE]}$ is numerically precise and avoids implementation-specific details, which permits compatibility across neuromorphic platforms~\cite{nir}.
However, it is too abstract to execute as $\mathbb{P}_{[\rm Circuit]}$, where it needs to be describable by a Turing machine.

Some simulators (e.g. BRIAN \cite{brian}, NEURON \cite{neuron}) take ODEs as inputs and executes them by solving the equations using \emph{discretisation methods}, such as Euler or Runge-Kutta.
To describe the first transformation $\mathbb{P}_\text{[ODE]} \to \mathbb{P}_\text{[Discrete]}$, we must take the same approach.
This transformation is synonymous with the studied problem of \emph{discretisation of dynamical systems}, which has extensive literature in the neuromorphic space  \cite{cessac, cessac2, numerical-methods}.

Computational primitives in the $\mathbb{P}_\text{[Discrete]}$ space are discrete in time, but continuous in their feature space.
A continuous space requires further quantisation to be computable on digital hardware, where most computer hardware and programs use the IEEE754 floating point standard as a reliable approximation \cite{ieee754}.
We acknowledge that the mapping from $\mathbb{R}$ to floating point is not isomorphic, but consider it sufficient for this paper.

Floating point operations are more complex than their integer counterparts \cite{fixvsfloat, fixvsfloat2}, which is why it is common practice to first \emph{quantise} the space into a quotient space $\mathbb{Q}$, with purely integer operations \cite{quantization, quantization2}.
For this we define our second necessary transformation, \emph{quantisation} $\mathbb{P}_\text{[Discrete]} \to \mathbb{P}_\text{[Quantised]}$.

Finally, we define a \emph{translation} step $\mathbb{P}_\text{[Quantised]} \to \mathbb{P}_\text{[Circuit]}$, which converts the discretised equation in $\mathbb{Q}$ to a digital circuit that can be executed on an FPGA or ASIC.
The space $\mathbb{P}_\text{[Circuit]}$ serves as a lowered $\mathbb{P}_\text{[Quantised]}$ space, where additional care is required at the boundaries.

\subsection{Advantages for hardware development}
\label{sect:advantages}
Our theory permits the formulation of a transformation function $T$ from computable model $\mathcal{M}_A$ to $\mathcal{M}_B$ in the context of \emph{hardware development} via
\begin{equation}
  \label{eq:trans}
  T\colon \mathbb{P}_{[\mathcal{M}_A]} \to \mathbb{P}_{[\mathcal{M}_B]}.
\end{equation}
The theory above gives us the powerful notion of the \emph{invariant primitive set} $\mathbb{P}$.
As we transform a primitive in $\mathbb{P}$ from its original ODE formulation to a circuit representation, we gain two advantages:
\subsubsection{Primitive-level Verification}
The development flow we suggest uses $\mathbb{P}_{[\mathcal{M}_A]}$ as the \emph{specification}, whilst developing $\mathbb{P}_{[\mathcal{M}_B]}$ as the \emph{implementation}; this allows for a straight-forward implementation of a neuromorphic hardware system that is decomposed into discrete transformations.
It is important for such a function $T$ to have an effective \emph{closeness measure} ($\mathbb{P}_{[\mathcal{M}_A]} \approx \mathbb{P}_{[\mathcal{M}_B]}$) to ensure the transformation quality has been retained, which we leave up to the implementation.

\subsubsection{Arbitrary Algorithm Support}
If an algorithm can be defined in NIR (or by $\mathbb{P}$), our approach supports it.
Using NIR assumptions, a high-level SNN can be decomposed into relatively few primitives; by correctly implementing a transformation $T$, we decompose the problem of correctly implementing an SNN accelerator into correctly implementing the primitives of the accelerator.

\section{\NAME Framework}
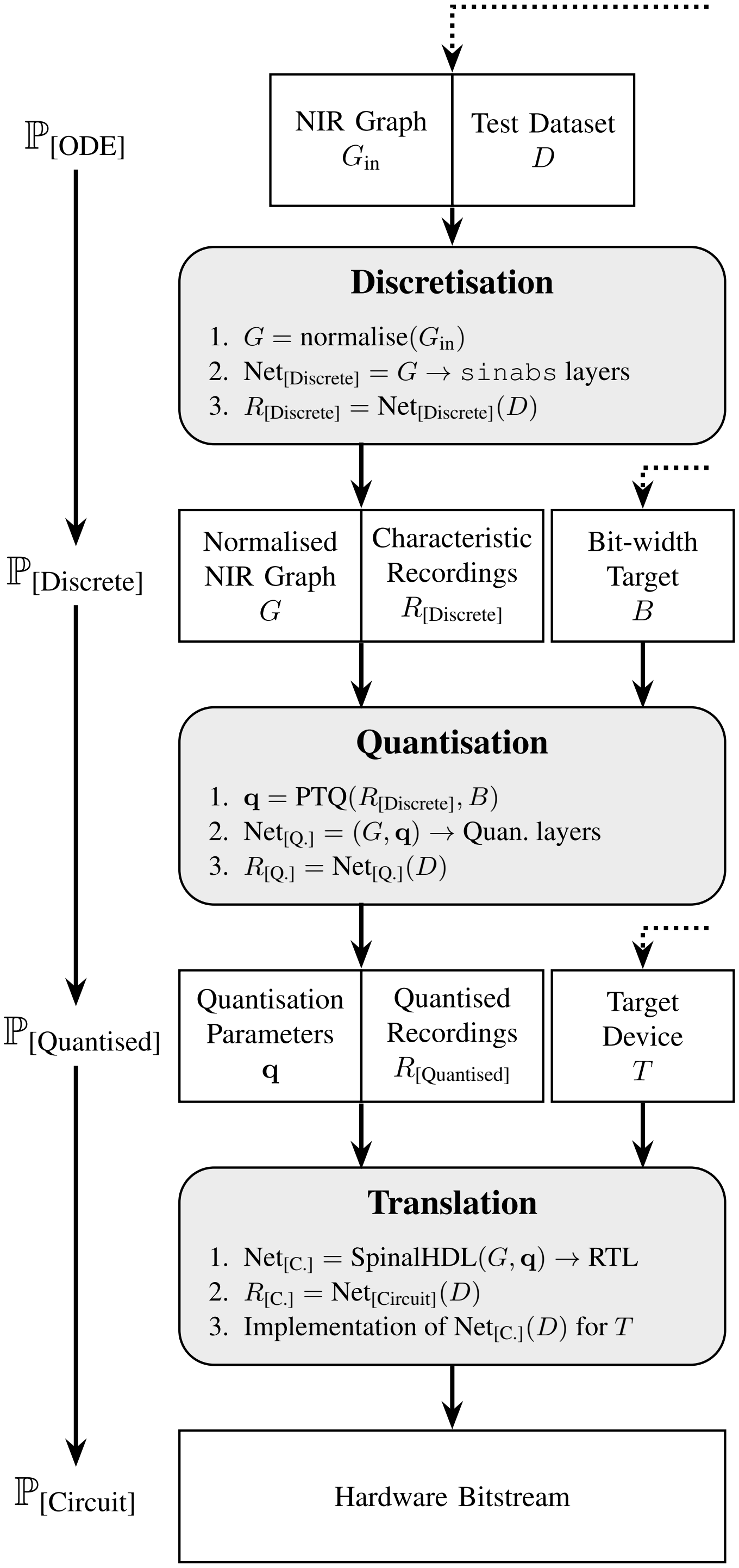
\begin{figure}
  \centering
  \newcommand\processblockContent[4]{%
  \begin{minipage}{0.67\columnwidth}
    \begin{centering}
      \large\textbf{#1}\par
    \end{centering}
    \vspace{0.6em}
    \fontsize{9.5pt}{12pt}\selectfont
    \begin{enumerate}[leftmargin=*, nosep, label=\arabic*.]
      \item #2
      \item #3
      \item #4
    \end{enumerate}
  \end{minipage}}

\newcommand{\datablock}[3]{%
  \node[datablock, #2] (#1) {#3};%
}

\newlength{\leftlabeleast}
\setlength{\leftlabeleast}{-0.375\columnwidth}
\addtolength{\leftlabeleast}{-0.25cm}

\def\arrowwidth{1.5pt}
\begin{tikzpicture}[
  scale=1.0,
  >=Stealth,
  node distance=0.6cm,
  datablock/.style={
    rectangle, draw, thick,
    minimum width=0.75\columnwidth,
    minimum height=1.6cm,
    align=center,
  },
  subdatablock/.style={
    rectangle, draw, thick,
    minimum width=0.25\columnwidth,
    minimum height=1.6cm,
    align=center,
  },
  processblock/.style={
    rectangle, rounded corners=12pt, draw, thick,
    fill=gray!15,
    minimum width=0.75\columnwidth,
    minimum height=2.4cm,
    inner sep=6pt,
  },
  plabel/.style={
    anchor=east,
    font=\Large,
    text width=0.2\columnwidth,
    align=center,
  },
  leftarrow/.style={
    ->, line width=\arrowwidth, font=\Large,
  },
  rightarrow/.style={
    ->, line width=\arrowwidth,
  },
  dashedarrow/.style={
    ->, dotted, line width=\arrowwidth, font=\Large
  },
]
  \def\ypos{0}

  \node[subdatablock, at={(-0.125\columnwidth, \ypos)}] (d1a) {NIR Graph\\$G_\text{in}$};
  \node[subdatablock, right=-\pgflinewidth of d1a] (d1b) {Test Dataset\\$D$};
  \node[fit=(d1a)(d1b), inner sep=0pt] (d1) {};

  \def\ypos{-2.5cm}
  \node[processblock, at={(0, \ypos)}] (p1) {\processblockContent
    {Discretisation}
    {$G = \text{normalise}(G_\text{in})$}
    {$\text{Net}_\text{[Discrete]} = G \to \text{\texttt{sinabs} layers}$}
    {$R_\text{[Discrete]} = \text{Net}_\text{[Discrete]}(D)$}};

  \def\ypos{-5.3cm}
  \node[subdatablock, at={(0, \ypos)}] (d2b) {Characteristic\\Recordings\\$R_\text{[Discrete]}$};
  \node[subdatablock, left=-\pgflinewidth of d2b] (d2a) {Normalised\\NIR Graph\\$G$};
  \node[subdatablock, right=-(\pgflinewidth - 3) of d2b] (d2c) {Bit-width\\Target\\$B$};
  \node[fit=(d2a)(d2b), inner sep=0pt] (d2ab) {};
  \node[fit=(d2ab)(d2c), inner sep=0pt] (d2) {};

  \def\ypos{-8.1cm}
  \node[processblock, at={(0, \ypos)}] (p2) {\processblockContent
    {Quantisation}
    {$\mathbf{q} = \text{PTQ}(R_\text{[Discrete]}, B)$}
    {$\text{Net}_\text{[Q.]} = (G,\mathbf{q}) \to \text{Quan. layers}$}
    {$R_\text{[Q.]} = \text{Net}_\text{[Q.]}(D)$}};
  \def\ypos{-10.9cm}
  \node[subdatablock, at={(0, \ypos)}] (d3b) {Quantised\\Recordings\\$R_\text{[Quantised]}$};
  \node[subdatablock, left=-\pgflinewidth of d3b] (d3a) {Quantisation\\Parameters\\$\mathbf{q}$};
  \node[subdatablock, right=-(\pgflinewidth - 3) of d3b] (d3c) {Target\\Device\\$T$};
  \node[fit=(d3a)(d3b), inner sep=0pt] (d3ab) {};
  \node[fit=(d3ab)(d3c), inner sep=0pt] (d3) {};

  \def\ypos{-13.7cm}
  \node[processblock, at={(0, \ypos)}] (p3) {\processblockContent
    {Translation}
    {$\text{Net}_\text{[C.]} =  \text{SpinalHDL}(G,\mathbf{q}) \to \text{RTL}$}
    {$R_\text{[C.]} = \text{Net}_\text{[Circuit]}(D)$}
    {Implementation of $\text{Net}_\text{[C.]}(D)$ for $T$}};

  \def\ypos{-16.5cm}
  \datablock{d4}{at={(0, \ypos)}} {Hardware Bitstream}

  \draw[dashedarrow] ($(d2c.north |- d1.north) + (0.8cm, 0.8cm)$) -- ([yshift=0.8cm]d1.north) -- (d1.north);
  \draw[rightarrow] (d1.south) -- (p1.north);
  \draw[rightarrow] ([yshift=0.8cm]d2ab.north) -- (d2ab.north);

  \draw[dashedarrow] ([yshift=0.5cm,xshift=0.8cm]d2c.north) -- ([yshift=0.5cm]d2c.north) -- (d2c.north) ;
  \draw[rightarrow] (d2ab.south) -- ([yshift=-0.8cm]d2ab.south);
  \draw[rightarrow] (d2c.south) -- ([yshift=-0.8cm]d2c.south);
  \draw[dashedarrow] ([yshift=0.5cm,xshift=0.8cm]d3c.north) -- ([yshift=0.5cm]d3c.north) -- (d3c.north) ;
  \draw[rightarrow] ([yshift=0.8cm]d3ab.north) -- (d3ab.north);
  \draw[rightarrow] (d3ab.south) -- ([yshift=-0.8cm]d3ab.south);
  \draw[rightarrow] (d3c.south) -- ([yshift=-0.8cm]d3c.south);
  \draw[rightarrow] (p3.south) -- (d4.north);

  \node[plabel, at={(\leftlabeleast, 0)}] (l1) {$\mathbb{P}_\text{[ODE]}$};
  \node[plabel, at={(\leftlabeleast, -5.3cm)}] (l2) {$\mathbb{P}_\text{[Discrete]}$};
  \node[plabel, at={(\leftlabeleast, -10.9cm)}] (l3) {$\mathbb{P}_\text{[Quantised]}$};
  \node[plabel, at={(\leftlabeleast, -16.5cm)}] (l4) {$\mathbb{P}_\text{[Circuit]}$};

  \draw[leftarrow] (l1.south) -- (l2.north);
  \draw[leftarrow] (l2.south) -- (l3.north);
  \draw[leftarrow] (l3.south) -- (l4.north);
\end{tikzpicture}

  \caption{\label{fig:toolchain} The three compilation steps in our framework. \textbf{Left}: The intermediate representations and their relations (see Section~\ref{sect:trans}). \textbf{Right}: The implementation, \NAME. The input NIR graph $G_\text{in}$ is discretised, quantised and translated into hardware resulting in an FPGA-executable hardware bitstream. }
\end{figure}

\emph{\NAME} implements our proposed theoretical framework (Section~\ref{sect:theory}) for exploration of neuromorphic FPGA streaming dataflow accelerators.
Figure~\ref{fig:toolchain} visualises the implementation of compiling $\mathbb{P}_{[\text{ODE}]} \to \mathbb{P}_{[\text{Circuit}]}$ \eqref{eq:square}, based on a small set of primitives:
$$\mathbb{P} = \{\mathtt{Affine},\enspace \mathtt{LI},\enspace \mathtt{LIF}\}$$

The three transformations of \NAME are (i) discretisation, (ii) quantisation and (iii) translation, the quality of which are ensured with our \emph{transformation closeness measure}.

\subsection{Transformation Closeness $\approx$}
\label{sect:closeness}
To quantify the quality of a transformation \eqref{eq:trans}, we introduce the output closeness measure $\approx$ via empirical observation based on an input dataset, shown at the top of Figure~\ref{fig:toolchain}.

\begin{algorithm}
  \caption{Output Closeness Measure of \NAME}
  \label{alg:close}
  \small
  \begin{algorithmic}[1]
    \Require NIR graph $G$, dataset $D$,
    initial network $N$, transformed network $T(N)$, distance metric $d(\cdot, \cdot)$.
    \Ensure transformation closeness $c \in \mathbb{B}$.
    \State $c \gets \textbf{true}$
    \For{$x \in D$}
      \State $x_\text{pre} \gets x$,\quad $x_\text{post} \gets x$
      \For{$p \in G$}
        \State $x_\text{pre} \gets N.p(x_\text{pre})$ \Comment{Output of $p$ in $N_\text{pre}$}
        \State $x_\text{post} \gets T(N).p(x_\text{post})$ \Comment{Output of $p$ in $N_\text{post}$}
        \State $c \gets c \land (d(x_\text{pre},\ x_\text{post}) > d_\text{min})$ \Comment{Distance function}
      \EndFor
    \EndFor
    \State \Return c
  \end{algorithmic}
\end{algorithm}

Given an input graph, a dataset, executable pre- and post-transformation networks, and an error threshold, Algorithm~\ref{alg:close} defines the function to evaluate the quality of a transformation.
The function 1)~iterates through each dataset sample, 2)~decomposes the graph into enumerated primitives, 3)~steps the sample through each primitive, recording the distance between pre- and post-transformation outputs, and 4)~returns whether all primitive's outputs are below the distance threshold.

The distance function $d$ depends on whether non-spiking or spiking outputs are used. 
For non-spiking output we choose the Signal-to-Quantisation-Noise (SQNR) \cite{sqnr}  metric with a minimum threshold $d_\text{thresh}$ of 6 dB (based on heuristics).
The Kistler $\Gamma$ metric is used \cite{kistler-reduction} for spiking outputs and parametrisation of $\Delta = \pm1$, which relaxes spike mismatches of 1 timestep due to quantisation errors, discussed in Section~\ref{sect:primitive-verification}.

\subsection{Discretisation: $\mathbb{P}_\text{\emph{[ODE]}} \to \mathbb{P}_\text{\emph{[Discrete]}}$}
\label{sect:discretization}
The first transformation $\mathbb{P}_\text{[ODE]} \to \mathbb{P}_\text{[Discrete]}$ takes a NIR graph and dataset as input, and produces a representation of primitives with discretised time, represented by Python functions.
Our discretisation transformation involves i)~spatial normalisation and ii)~primitive function mapping.

The compiler \emph{normalises} the input graph with a transformation to a feed-forward spatial architecture that enforces a total ordering, and verifies the shapes at each interface.
Then, it maps the individual primitives to the layers of a pre-existing simulator \texttt{sinabs}\cite{sinabs}, a PyTorch-based deep learning library that supports NIR.

\texttt{sinabs} describes the LI with the discretisation (Forward Euler) of the (leak-less) integrator, and then adds a leak term:
\begin{equation}
  \label{eq:sinabs-li}
  v_\text{mem}(t+1) = \alpha v_\text{mem}(t) + (1 - \alpha) \sum I(t)
\end{equation}
with $\alpha = e^\frac{-dt}{\tau}$ relating the timestep to the membrane time constant, a result of the discretization.
We represent $\mathbb{P}_\text{[Discrete]}$ as the collection of \texttt{sinabs} functions.
The test dataset is used to generate recordings $R_\text{[Discrete]}(p,v)$ for each variable $v$ of each primitive $p$,  used as the reference for the Quantisation step's closeness function ($x_\text{pre}$ of Algorithm~\ref{alg:close}).
\begin{figure*}[h!tbp]
  \centering
  \begin{subfigure}[b]{0.48\linewidth}
    \centering
    \includegraphics[width=\linewidth]{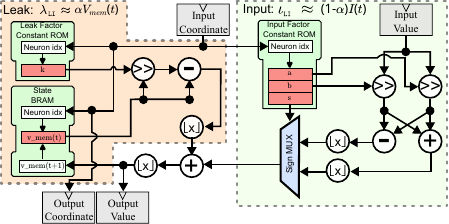}
    \caption{$\mathtt{LI}$ as a circuit ($\mathtt{LI}_\text{[Circuit]} \in \mathbb{P}_\text{[Circuit]}$) with dense output.}
    \label{fig:li-circuit}
  \end{subfigure}
  \hfill
  \begin{subfigure}[b]{0.48\linewidth}
    \centering
    \includegraphics[width=\linewidth]{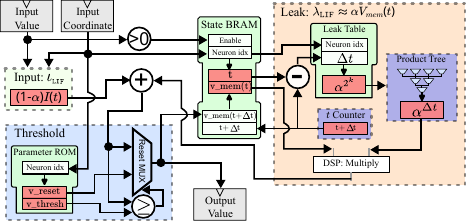}
    \caption{$\mathtt{LIF}$ as a circuit ($\mathtt{LIF}_\text{[Circuit]} \in \mathbb{P}_\text{[Circuit]}$) with sparse output.}
    \label{fig:lif-circuit}
  \end{subfigure}
  \caption{Hardware diagrams of $\mathtt{LI}$ and $\mathtt{LIF}$ neuromorphic primitives realised as circuits ($\mathbb{P}_\text{[Circuit]}$).}
  \label{fig:circuits}
\end{figure*}

\subsection{Quantisation: $\mathbb{P}_\text{\emph{[Discrete]}} \to \mathbb{P}_\text{\emph{[Quantised]}}$}
\label{sect:quantization}
Quantisation works off a scalar bit-width B, which sets the amount of bits to use for representation of each primitive's parameters.
The role of quantisation is then to find a quantisation format such that the behaviour of each primitive $\mathbb{P}_\text{[Quantised]}$ matches the behaviour of the adjacent primitive in $\mathbb{P}_\text{[Discrete]}$ according to the closeness metric (Algorithm~\ref{alg:close}).
Our quantisation method utilises a PTQ calibration to determine the appropriate formats, with support for a user-defined QAT method on the calibrated network.

Our PTQ method is based on real-valued parameters of the NIR graph $G$ and the discrete recordings $R_\text{[Discrete]}(p,v)$.
PTQ produces a \emph{quantisation map} which maps each variable $v$ of each primitive $p$ to a tuple of quantisation parameters:
\begin{equation}
  \label{eq:q}
  \mathbf{q}(p, v) = (b_\text{int}, b_\text{frac}, b_\text{sign}).
\end{equation}
The output tuple produces the number of integer, fractional, and sign bits for that primitive--variable pair confined by $B$.

For each $(p, v)$ pair, the PTQ method determines the tuple as follows:
\begin{align}
  \label{eq:quant-sign}
  \!\!\!\!\!b_\text{sign} &\!=\! \begin{cases} 1 & \text{if } \min R_\text{[Discrete]}(p,v) < 0 \\ 0 & \text{otherwise} \end{cases} \\
  \label{eq:quant-int}
  \!\!b_{\text{int}} &\!=\!
                       \begin{cases}
                         \lceil \log_2(|\!\max R_\text{[Discrete]}(p,v)|\! +\! 1) \rceil\! +\! 1 &\!\!\!\! \text{if } b_\text{sign} = 1 \\
                         \lceil \log_2(\max R_\text{[Discrete]}(p,v) + 1) \rceil        &\!\!\!\! \text{if } b_\text{sign} = 0
                       \end{cases} \\
  \label{eq:quant-frac}
  \!\!\!b_{\text{frac}} &\!=\! B - b_{\text{int}}
\end{align}
Eq.~\eqref{eq:quant-sign} determines the sign, Eq.~\eqref{eq:quant-int} computes the number of integer bits needed to represent the observed maximum, and
Eq.~\eqref{eq:quant-frac} allocates the remaining bit budget to the fractional part.
Together, the three equations ensure that every observed value in $R_\text{[Discrete]}(p, v)$ is representable within the $B$-bit budget, with no bits wasted on unused range.

With $\mathbf{q}$ \eqref{eq:q}, we construct the executable network $\text{Net}\textsubscript{[Quantised]}$.
We take \texttt{sinabs} functions, and modify them to perform operations using a implementation of fixed-point arithmetic for the forward pass.
To support QAT, we wrap the fixed-point arithmetic operations to produce gradients on the backwards pass; a clipped STE for quantisation, and a surrogate gradient with a learnable threshold parameter for the spiking non-linearity.

Finally, we use $\text{Net}\textsubscript{[Quantised]}$ to create recordings $R_\text{[Quantised]}(p,v)$.
Our closeness metric defined in Algorithm~\ref{alg:close} is then used to evaluate $\mathbb{P}_\text{[Quantised]} \approx \mathbb{P}_\text{[Discrete]}$, which determines a successful compilation.

\subsection{Translation: $\mathbb{P}_\text{\emph{[Quantised]}} \to \mathbb{P}_\text{\emph{[Circuit]}}$}
\label{sect:translation}
The final step of converting NIR into an FPGA circuit is to translate the normalised graph with its quantised parameters into primitives written in a Hardware Description Language (HDL).
We use SpinalHDL \cite{spinalhdl}, a domain-specific language in Scala; $\mathbb{P}_\text{\emph{[Circuit]}}$ is expressed by SpinalHDL, whereas the mapping $\mathbb{P}_\text{\emph{[Quantised]}} \to \mathbb{P}_\text{\emph{[Circuit]}}$ is written with Scala.
The inputs are the normalised graph $G$, and parameter quantisation mapping $\mathbf{q}$ (Sections~\ref{sect:discretization} and~\ref{sect:quantization}).
We architect our circuit primitives with respect to the input and output sparsity behaviour of the given primitive.
Our design choices for $\mathbb{P}_\text{[Circuit]}$ prioritise throughput over resource utilisation, we use additional DSPs and BRAMs to maximise the saturation of the pipeline.

\subsubsection{$\mathtt{LI}_\text{[Circuit]}$}
A $\mathtt{LI}_\text{[Circuit]}$ outputs all its neuron's voltages at each timestep, making it a \emph{dense} output with a constant $dt = 1$.
A fixed $dt$ allows us to implement \eqref{eq:sinabs-li} efficiently, without a DSP:~both coefficients are approximated as sums of two signed powers \cite{li2019apot, hartley1996csd, de2019table}, computed with shifts and a single adder.
We approximate the first factor $\alpha \approx 1 - 2^{-k}$, and the second $(1-\alpha) \approx 2^{-1} + s 2^{-b}$, where $k, a, b$ are shift amounts and $s \in {-1, 0, +1}$, all determined at compile time from each neuron's $\tau$.
Such approximations lead to a DSP-free implementation: both $\alpha$ multiplications reduce to shift-and-add networks.

As we know $\mathtt{LI}_\text{[Circuit]}$ to have dense behaviour, the unit accumulates its inputs until all packets of a timestep have been received, in effect performing the summation of \eqref{eq:sinabs-li}.
The leak and input computation is shown in Figure~\ref{fig:li-circuit}, where the two terms are separated into distinct data paths.
The circuit expresses the leak computation as a binary shift $\lambda_{\tt{LI}}(v_\text{mem}(t)) = \lfloor{v_\text{mem}(t)\rfloor - (v_\text{mem}(t) >> k)}$, with a memory for each neuron's $k$ and $v_\text{mem}(t)$, with the latter being updated after each computation.
The two-degree input computation $\iota$ works similarly, but requires no state:
\begin{equation}
  \label{eq:iota}
  \iota_{\tt{LI}}(I(t)) = \begin{cases}
    (I(t) \gg a) + (I(t) \gg b) & s = +1 \\
    (I(t) \gg a) - (I(t) \gg b) & s = -1 \\
    (I(t) \gg a) & s = 0
  \end{cases}
\end{equation}

\subsubsection{$\mathtt{LIF}_\text{[Circuit]}$}
A $\mathtt{LIF}_\text{[Circuit]}$ often has a \emph{dense} input that it filters to a \emph{sparse} output, and we design the architecture accordingly.
The first term of \eqref{eq:sinabs-li} is processed the same as in $\mathtt{LI}_\text{[Circuit]}$, $(1-\alpha)$ is uniformly applied to each incoming input.
The second term, however, is sparsely processed; the membrane voltage is leaked by $\alpha^{\Delta t}$, where $\Delta t$ is the number of timesteps since the last input spike to this neuron.

Our $\mathtt{LI}$ and $\mathtt{LIF}$ circuits uses the same input logic (Eq.~\eqref{eq:iota}), but the $\mathtt{LIF}$ changes the leak and adds a threshold calculation.
To derive $\alpha^{\Delta t}$ during a non-zero input, we utilise a product tree and DSP to maintain accuracy at large $\Delta t$ and reduce the utilisation imposed by a shift-add network.
To minimise the depth of the product tree, we pre-compute and store $\alpha^{2^k}$ which avoids storing $\alpha^{\Delta t}$ for all timesteps and neurons, instead selecting a neuron's row by index and masking it using bits of $\Delta t$.
The thresholding logic adds a small ROM for each neuron's reset and threshold voltage, combined with a multiplexer that drives the output value.
It becomes necessary to introduce state memory, which we pair with a timestep ($t$) counter to keep track of when the membrane voltage for a specific neuron has changed.

\subsubsection{$\mathtt{Affine}_\text{[Circuit]}$}
The $\mathtt{Affine}$ primitive is a common linear transformation: $WI + b$.
$\mathtt{Affine}_\text{[Circuit]}$ consists of a partial product to calculate $w_{ij}I_i$ followed by an accumulator-bias unit to sum them together and apply the bias of each neuron.
The partial product is optionally configured single or multi-bit output, as can be seen in Figure~\ref{fig:arch}.
With multi-bit input, we infer a DSP to calculate $w_{ij}I_i$, which can be simplified to a multiplexer in the case of a single-bit input (e.g., from a preceding $\tt{LIF}_\text{[Circuit]}$).

$\mathtt{Affine}_\text{[Circuit]}$ exposes a performance hyperparameter for the width of the multiply-and-accumulate (MAC) operations per clock in the partial product.
The units of our realisation set $\mathbb{P}_\text{[Circuit]}$ either output each neuron in a linear order, or one per transaction, enabling us to efficiently pipeline weight retrieval from BRAM that scales with the number MAC operations ($N$); for example if the first address is zero, we either fetch $w_0,\dots,w_{N-1}$, or just 0.
This hyperparameter lets us compromise between latency and utilisation, definable from the user interface.

\subsection{Deployment}
\label{sect:deployment}
Whilst $\mathbb{P}_\text{[Circuit]}$ represents a graph as logic gates, it still needs to be placed onto physical programmable logic.
We do not formally consider the deployment stage as part of the compiler, but use it to validate the model's hardware accuracy and generate utilisation numbers.

We target the PYNQ-Z2\footnote{\url{https://www.amd.com/en/corporate/university-program/aup-boards/pynq-z2.html}} hardware platform, which offers the PYNQ library for interfacing with designs through Python.
The chip uses a Zynq-7000 SoC with 13,300 logic cells, 630KB of BRAM and 220 DSP slices, which we use Vivado 2022.1 to generate a bitstream for.
A graph in $\mathbb{P}_\text{[Circuit]}$ consists of HDL files that are inserted into a Vivado block design; we connect the design to the high-performance memory ports to interface with it via PYNQ, using custom drivers.

\begin{figure}[h]
  \centering
  \includegraphics[width=0.50\textwidth]{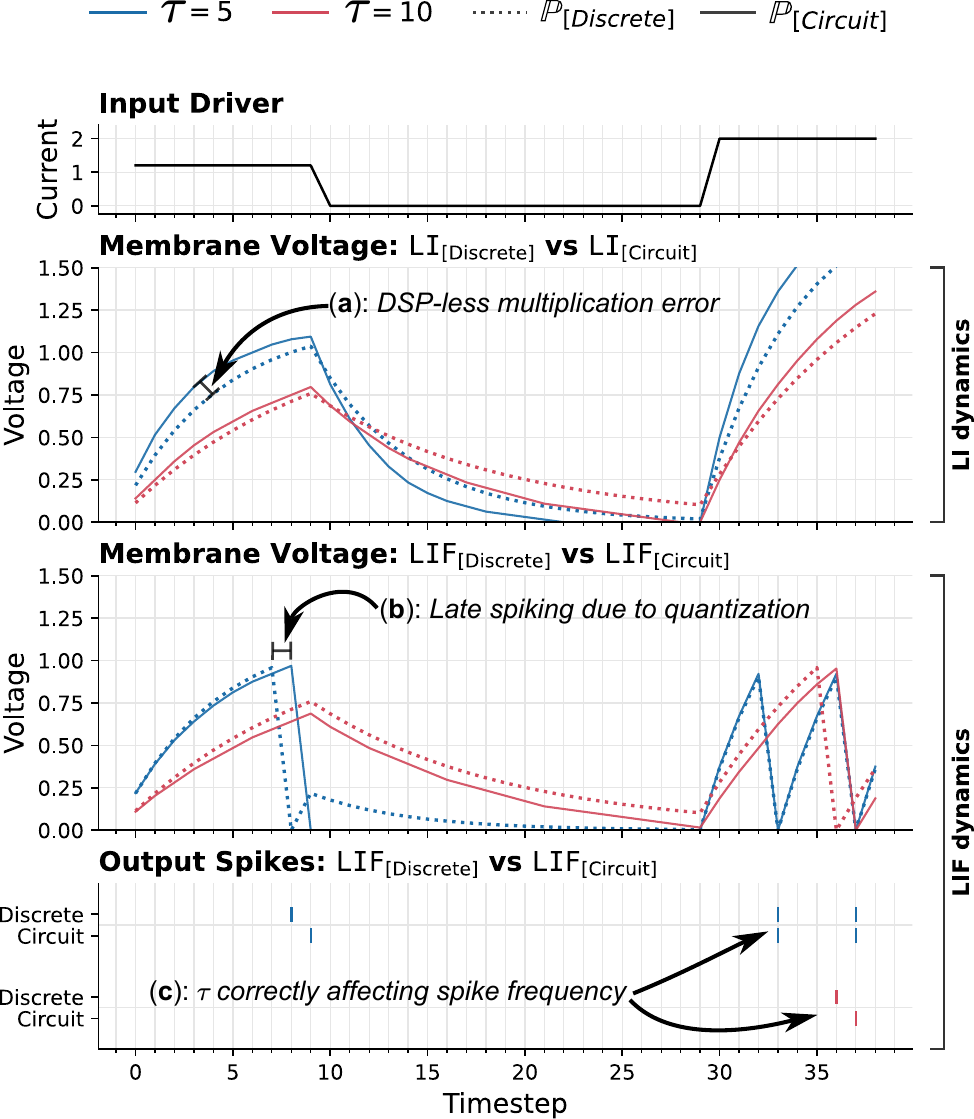}
  \caption{Membrane voltage and spikes of $\mathtt{LI}$ and $\mathtt{LIF}$ primitives, comparing the specification ($\mathbb{P}_\text{[Discrete]}$) with the implementation ($\mathbb{P}_\text{[Circuit]}$) under the same input.
    Analysing an implementation based on primitives identifies systematic errors such (a) errors from arithmetic approximations, (b) late spiking due to quantisation and (c) correct parameter representation.}
  \label{fig:verification}
\end{figure}

\section{Evaluation}
\label{sect:evaluation}

\begin{figure*}[!t]
  \centering
  \includegraphics[width=0.7\textwidth]{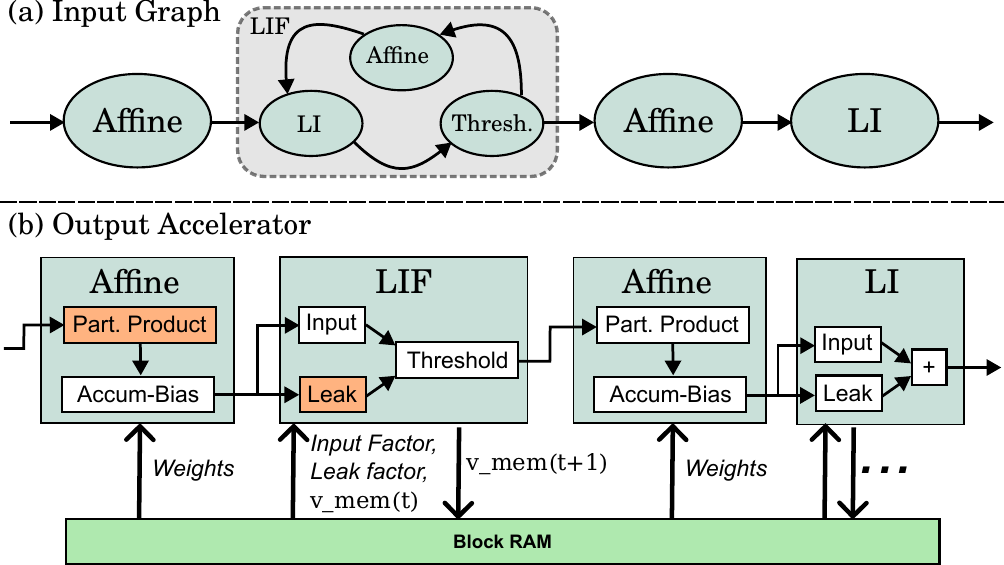}
  \caption{Example input and output of \NAME, based on network evaluated in Section~\ref{sect:mnist}. \textbf{(a)} The input NIR graph, where nodes are represented as ODEs ($\mathbb{P}_\text{{[ODE]}}$). \textbf{(b)} The output RTL code, which represents a circuit ($\mathbb{P}_\text{{[Circuit]}}$), annotated with modules and data flow, with orange modules indicating DSP usage.}
  \label{fig:arch}
\end{figure*}

\label{sect:evaluation}
We proceed to evaluate our claims for designing neuromorphic hardware specified by NIR based on our minimal implementation: \emph{\NAME}.
First, we proceed with \emph{primitive-level verification} by demonstrating how the success of a transformation can be empirically quantified with a given input.
Second, we compile and evaluate two representative NIR graphs: (i) a novel algorithm for spiking wavelets tested on the MIT-BIH~\cite{mitbih} dataset, and (ii) a common machine-learning task, classifying MNIST~\cite{lecun2010mnist} digits, in comparison with Spiker+~\cite{spiker+}.
All compiled designs target a clock speed of 100MHz.

\subsection{Primitive-Level Verification}
\label{sect:primitive-verification}

With primitive-level verification (Section~\ref{sect:advantages}) we are able to quantify how accurately an implementation realises a specification, by comparing measurements of run-time variables.
We show this on two primitives, $\mathtt{LI}$ and $\mathtt{LIF}$, using their discrete realisation ($\mathtt{LI}_\text{[Discrete]}$ and $\mathtt{LIF}_\text{[Discrete]}$) as the \emph{specification}, and the circuit realisation ($\mathtt{LI}_\text{[Circuit]}$ and $\mathtt{LIF}_\text{[Circuit]}$) as the \emph{implementation}.

Figure~\ref{fig:verification} demonstrates this in the context of membrane voltage and spike dynamics, over two different membrane time constants, ($\tau$ as in \eqref{eq:sinabs-li}).
In $\mathtt{LI}_\text{[Circuit]}$, an error arises due to the approximation of the leak and input coefficients (discussed in Section~\ref{sect:translation}) for the DSP-less implementation.
In the pictured example, at $\tau = 5 \text{timesteps}$, quantisation effects result in a lower timestep:membrane constant ratio $\alpha$, becoming $38\%$ larger than the source.
This resulting in less stable behaviour which can be observed in the figure.
In $\mathtt{LIF}_\text{[Circuit]}$, whilst the value is closer due to the usage of a DSP, we see quantisation errors in time: the $\mathtt{LIF}_\text{[Discrete]}$ fires earlier (timestep 7) compared to $\mathtt{LIF}_\text{[Circuit]}$ (timestep 8).
At timestep 7, $\mathtt{LIF}_\text{[Discrete]}$'s membrane voltage was at 1.0016, a small increase above the threshold voltage (1.0).
$\mathtt{LIF}_\text{[Circuit]}$ is quantised to represent decimals with 6 bits, which gives a precision of $1/64 = 0.0156$, therefore underflowing the threshold and spiking in the next timestep.

In \NAME, we automate verification with distance functions defined in Section~\ref{sect:closeness}.
In the instance of Figure~\ref{fig:verification}, with our defined minimum threshold of 6 dB, we consider $\mathtt{LI}_\text{[Discrete]} \approx \mathtt{LI}_\text{[Circuit]}$, as it scores an SQNR of 15.22 dB and 16.06 dB for $\tau=5$ and $\tau=10$ respectively.
For LIF, as the output is spiking, we instead use the Kistler $\Gamma$ metric with outline $\Delta = \pm1$ relaxation, which scores the expected 1.0, meaning $\mathtt{LIF}_\text{[Discrete]} \approx \mathtt{LIF}_\text{[Circuit]}$ for this sample.

\subsection{Signal encoding with spiking wavelets}
\label{sect:wavelets}
\begin{table}[h]
  \centering
  \caption{Reconstruction accuracy of the spiking encoder
    ($c{=}2$, $K{=}7$) across spike thresholds $\theta_\mathrm{thr}$ at 24 bit quantisation.
    We use 50 one-second MIT-BIH samples~\cite{mitbih}).
    Event rates in parentheses.
  }
  \label{tab:swavelet}
  \begin{tabular}{lrlrl}
    \toprule
    & \multicolumn{2}{c}{Reference} & \multicolumn{2}{c}{\(\mathbb{P}_\text{[Circuit]}\)} \\
    \cmidrule(lr){2-3}\cmidrule(lr){4-5}
    $\theta_\mathrm{thr}$ & nRMSE & & nRMSE & \\
    \midrule
    0.1 & $0.002\,{\scriptstyle\pm 0.004}$ & {\scriptsize(5.28)} & $0.002\,{\scriptstyle\pm 0.004}$ & {\scriptsize(5.41)} \\
    0.2 & $0.007\,{\scriptstyle\pm 0.010}$ & {\scriptsize(4.54)} & $0.007\,{\scriptstyle\pm 0.010}$ & {\scriptsize(4.65)} \\
    0.5 & $0.035\,{\scriptstyle\pm 0.021}$ & {\scriptsize(3.22)} & $0.037\,{\scriptstyle\pm 0.024}$ & {\scriptsize(3.17)} \\
    1.0 & $0.098\,{\scriptstyle\pm 0.032}$ & {\scriptsize(1.92)} & $0.111\,{\scriptstyle\pm 0.033}$ & {\scriptsize(1.75)} \\
    2.0 & $0.228\,{\scriptstyle\pm 0.088}$ & {\scriptsize(0.72)} & $0.249\,{\scriptstyle\pm 0.101}$ & {\scriptsize(0.59)} \\
    5.0 & $0.559\,{\scriptstyle\pm 0.197}$ & {\scriptsize(0.08)} & $0.544\,{\scriptstyle\pm 0.220}$ & {\scriptsize(0.05)} \\
    \bottomrule
  \end{tabular}
\end{table}

\begin{table*}[t]
  \caption{Accuracy and hardware results of compiling an MNIST SNN using \NAME, compared to Spiker+~\cite{spiker+}. Float accuracy refers to $\mathbb{P}_\text{[Discrete]}$ for \NAME and to SNNTorch for Spiker+.}
  \label{tab:mnist}
  \begin{center}
    \normalsize
    \begin{tabular*}{\textwidth}{@{\extracolsep{\fill}} llccccccc}
      \hline
      & & \multicolumn{3}{c}{Accuracy} & \multicolumn{4}{c}{Hardware} \\
      \cmidrule(lr){3-5} \cmidrule(lr){6-9}
      Design & W/A Bits & Source (float32) & \(\mathbb{P}_\text{[Quantised]}\) & \(\mathbb{P}_\text{[Circuit]}\) & Images / s\textsuperscript{*} & LUTs & DSPs & BRAMs\\
      \hline
      \multirow{2}{*}{\NAME} & 16/16 & \multirow{2}{*}{\textbf{97.09\%}} & \textbf{96.95\%} & \textbf{96.95\%} & 3636 & 13224 & 13 & 66.5\\
      & 7/7 & & 93.95\% & 93.95\% & \textbf{3636} & \textbf{6042} & 7 & 25.5\\
      \hline
      Spiker+~\cite{spiker+} & \textbf{6/4} & 96.83\% & -- & 93.85\% & 1282 & 7612 & \textbf{0} & \textbf{18}\\
      \hline
    \end{tabular*}
  \end{center}
  \vspace{-0.5em}
  {\small \textsuperscript{*}Upper bound: calculated via cycle-accurate simulation (Icarus), excluding DMA, PS and Python driver overhead.}
\end{table*}

In signal processing, \emph{wavelets} represent signals as a collection of scaled and shifted atoms~\cite{wavelet}.
Wavelets guarantee stable representations for robust encoding and decoding mechanisms under favourable compression rates.
Recent work reformulates spike-based signal encoders as time-causal wavelet frames, showing they can reconstruct signals with accuracy comparable to continuous wavelet transforms while producing sparse, event-driven representations suited to neuromorphic hardware~\cite{pedersen2026encoding}.
A spike-based wavelet encoder can be described as the NIR graph $$\mathtt{Affine}(1) \to \mathtt{LI}(7) \to \mathtt{Affine}(7) \to \mathtt{LIF}(16).$$

We import the spiking wavelet encoder NIR graph into $\mathbb{P}_\text{[Discrete]}$, compile it to $\mathbb{P}_\text{[Circuit]}$ and compare the reconstruction accuracy on the MIT-BIH dataset \cite{mitbih} against the reference implementation of~\cite{pedersen2026encoding}.
Table \ref{tab:swavelet} shows the results of a parameter sweep across threshold values, with a ratio between the wavelet channels of $c = 2$ across $K = 7$ scale channels (6 bandpass and 1 lowpass).
Table~\ref{tab:swavelet} sweeps the spike threshold and compares reconstruction accuracy using a least-squares decoder as in~\cite{pedersen2026encoding}.
The spike rates in parenthesis shows the amount of spikes the encoder emits per timestep.
Our hardware's encoder ($\mathbb{P}_\text{[Circuit]}$) performs close to on-par with the reference implementation.

The compiled encoder was deployed on a PYNQ-Z2 (Section~\ref{sect:deployment}).
Simulating 10 back-to-back samples of 1 second at 360Hz, the design encodes a one-second sample in 352~$\mu s$, leading to a throughput of 2840 samples per second.
The encoding time is dominated by the dense arithmetic of the first $\tt{Affine}$ and $\tt{LI}$ layers, taking 36\% and 43\% of the time, respectively.
With 16-bit parameters, the measured design utilises 4867 LUTs, 3 BRAM tiles and 32 DSPs.

These results give evidence to our claim that focusing on compiling NIR leads to a framework that can be applied to more algorithms, i.e.~improved generalisability.
The spiking wavelet encoder is a novel, recent publication that provided a NIR graph, based on which our framework enables direct compilation into a matching hardware implementation.
Next, we consider a network evaluated by another spiking dataflow compiler, Spiker+.

\subsection{MNIST Network}
\label{sect:mnist}
We evaluate a dense SNN structure used by Spiker+~\cite{spiker+}:
$$\mathtt{Affine}(784)~\to~\mathtt{LIF}(128)~\to~\mathtt{Affine}(128)~\to~\mathtt{LI}(10)$$
against the MNIST handwritten digit classification task.
We visualise this network in NIR and the resulting accelerator in Figure~\ref{fig:arch}.

Table~\ref{tab:mnist} presents the accuracies of \NAME and Spiker+ stages, presenting multiple quantisation options in our case, alongside the corresponding hardware utilisation and throughput in processed images per second.
Unlike Spiker+, we focus on optimising latency and throughput, and do not follow Spiker+' philosophy of not utilising DSPs and buffers for improved pipeline performance.

At 16 weight and activation bits, we demonstrate the produced accelerator can achieve a low accuracy drop ($- 0.14\%$) if accuracy is the governing constraint.
Our quantization approach achieves the best performance at 7 weight and activation bits (93.95\%), falling short of Spiker+'s quantization to 6 weight bits and 4 activation bits (93.85\%).
At 6 bits our quantization achieved a low accuracy of 89.08\%, and we omit its utilisation or throughput results.

As this work focusses on throughput, we highlight our upper bound for images per second to be 2.8x of Spiker+.
In exchange, we allow our accelerator to generate DSPs and use additional BRAMs for additional parallelisation and buffering, resulting in using 7 DSPs for $\mathtt{LIF}_\text{[Circuit]}$ and 41\% more BRAM usage for increased buffering and higher bit widths.

With these results we show how using NIR as an abstraction does not hinder an accelerator's competitiveness with existing research.
Together with the wavelet encoder, this gives evidence that a network describable by NIR \emph{implies} a network can be accelerated by \NAME.

\section{Discussion \& Conclusion}
In this paper, we set out to prove two main advantages of using NIR as the starting point for designing an accelerator: \emph{primitive-level verification}, and \emph{general applicability}.
The results of our framework show this distinctly, with the ability to understand what happens when a primitive is transformed from a continuous time domain to a circuit, and how the resulting circuit can be designed to compete with existing research, in this case Spiker+.

Using NIR as the hardware specification naturally yields a bottom-up development methodology: each primitive is implemented, verified against its continuous-time definition, and composed into larger networks.
This notion of a centralised specification for both neuromorphic hardware and algorithms allows improved certainty over whether a hardware platform will support a given algorithm, by specifying the compliance bounds at a primitive level.
In contrast, monolithic compiler flows only verify the network level, obscuring the source of numerical divergence.
The membrane voltage comparison in Fig.~\ref{fig:verification} illustrates this: discrepancies can be systematically detected at the granularity of a primitive.
Further, this notion of transformations invites neuromorphic designers across the stack to communicate using NIR.
Starting from NIR permits transformations between $\mathbb{P}_\text{[ODE]} \to \mathbb{P}_\text{[Circuit]}$ to simply be declared, freeing up focus for other engineering challenges.

We utilise the closeness metric in Algorithm~\ref{alg:close} to lower a NIR graph from an ODE representation to a circuit.
The metric is used to evaluate quantization (Section~\ref{sect:quantization}) and translation (Section~\ref{sect:translation}) transformations, but we scope out the discretization transformation to \texttt{sinabs}.
Replacing Sinabs as the simulation backend with a direct ODE solver over NIR's continuous-time primitives would allow for this comparison, which we leave as future work.

This lowering allows to directly compare a NIR graph evaluated in \NAME and Spiker+, illustrates that NIR not only offers wider network support, but also permits direct comparability from accelerator to accelerator.
Compared to Spiker+, \NAME~produces a higher-throughput design at the cost of increased utilisation, highlighting two approaches to running the same NIR graph.

Two limitations should be noted.
First, a limited set of neurons ($\mathbb{P}$) and networks are considered: the current implementation is restricted to feed-forward, sequential topologies, which prevents us from evaluating more representative networks.
NIR natively supports cyclic graphs, and extending \NAME to recurrent architectures is a natural next step that the existing pipeline structure already anticipates.
Second, this paper does not consider quantization-aware training, which is required to achieve state-of-the-art performance in heavily quantized setting, which is a limitation compared to, for instance, Spiker+.
Including quantization-aware training is an important next step, but does not limit the use of the compilation in this paper.

In the bigger picture, the compilation theory set in Section~\ref{sect:trans}, combined with our evaluation of \NAME in Section~\ref{sect:evaluation}, suggests a milestone in the efforts of unifying the neuromorphic ecosystem.
We propose to shift the high-level design decisions of designing neuromorphic accelerators entirely around NIR, or any commonly agreed intermediate representation, to accelerate progress in the field.

\bibliographystyle{IEEEtran}
\bibliography{references}

\end{document}